\documentclass[10pt,journal,a4paper]{IEEEtran}

\usepackage[T1]{fontenc}
\usepackage{mathtools,amssymb,amsthm}
\usepackage{newtxtext,newtxmath}
\usepackage{booktabs,array,graphicx,microtype}
\usepackage{xcolor,cite,tikz}
\usetikzlibrary{arrows.meta}
\definecolor{ink}{HTML}{20262E}
\definecolor{line}{HTML}{2E3A48}
\definecolor{wire}{HTML}{4F5966}
\definecolor{spoke}{HTML}{A7AFB9}
\definecolor{tint}{HTML}{D5E3F2}
\definecolor{shade}{HTML}{A3BFE0}

\usepackage{url}
\usepackage[hidelinks,
    pdftitle={Planar Counterexamples to the Li-Li Conjecture},
    pdfauthor={Xindan Zhang, Baochun Li, Zongpeng Li},
    pdfsubject={Multiple unicast in planar undirected networks},
    pdfkeywords={network coding, fractional routing, planar graphs, multiple unicast, treewidth}]{hyperref}
\usepackage{xurl}
\newtheorem{theorem}{Theorem}
\newtheorem{lemma}[theorem]{Lemma}
\newtheorem{proposition}[theorem]{Proposition}
\newtheorem{corollary}[theorem]{Corollary}
\newcommand{\flow}{R_{\mathrm{flow}}}
\newcommand{\code}{R_{\mathrm{code}}}
\newcommand{\dist}{\operatorname{dist}}
\newcommand{\grp}{\mathcal A}
\newcommand{\HH}{H}
\newcommand{\CC}{W}
\newcommand{\PX}{\mathcal P}
\newcommand{\QX}{\mathcal Q}
\newcommand{\dd}{\varepsilon}
\newcommand{\plate}[1]{\footnotesize
  \setlength{\tabcolsep}{#1}\renewcommand{\arraystretch}{1.12}}
\newcommand{\idea}[1]{\par\smallskip\noindent\textit{#1.}\enspace}
\newcommand{\nf}[1]{\mathsf N_{#1}}
\newcommand{\ffar}[1]{\mathsf F_{#1}}
\newcommand{\paptitle}{Planar Counterexamples to the Li--Li Conjecture}
\newcommand{\papbyline}{%
  \normalfont\linespread{1}\fontsize{12}{14.5}\selectfont
  Xindan~Zhang\(^{\ast}\), Baochun~Li\(^{\ast}\), Zongpeng~Li\(^{\dagger}\)\\
  {\fontsize{11}{14}\selectfont \(^{\ast}\)University of Toronto}\\
  {\fontsize{11}{14}\selectfont \(^{\dagger}\)Tsinghua University}}

\newcommand{\narrowfigure}{.975\linewidth}
\makeatletter
\let\origfootfmt\@makefntext
\renewcommand{\@makefntext}[1]{\origfootfmt{\fontsize{7.55}{9}\selectfont #1}}
\makeatother

\title{\paptitle}
\author{\papbyline}

\IEEEaftertitletext{\vspace{-2\baselineskip}}

\date{}
\begin{document}
\pagestyle{plain}
\maketitle
\thispagestyle{plain}
\begin{abstract}
Network coding can strictly outperform fractional routing for independent unicasts on a planar undirected graph with one capacity per edge shared by both directions. Over every finite field, three is the least treewidth of an undirected supply graph admitting a gain from fixed-schedule zero-error linear coding. The minimum remains three for simple bipartite planar graphs with unit capacities and distinct terminal leaves. Local parity checks let a hub compare records held by different sources. With \(\chi\) extra scalar entries and \(\rho\) references retained locally, our codes save \(\rho-2\chi\) transmissions per batch. On 27 vertices, 13 references and six extra entries yield a saving of one. A binary linear code serves 60 distinct ordered pairs at rate \(682/685\), above the routing optimum \(227/228\). On 25 vertices, 68 independent messages on 44 ordered pairs achieve \(754/757\) against \(251/252\). We give exact routing optima and show that coding capacity is one for both examples and two infinite families. The codes work over every nontrivial finite abelian group. Lean verifies the treewidth threshold and three finite binary separations.
\end{abstract}
\section{Introduction}\label{sec:intro}

An undirected link has a single capacity shared by both directions. In multiple unicast, each of \(k\) independent messages has a specified source and destination. Fractional routing can split a message among paths. Network coding~\cite{ACLY} also lets intermediate vertices combine information from different sources. In~2004, Li~and~Li~\cite{LL} conjectured that fractional routing can achieve every rate vector achievable by network coding in an undirected network. In the undirected \(k\)-pairs formulation of Harvey et~al.~\cite{HKL}, one maximizes a common multiplier of the demands. For unit demands, this multiplier is the common rate.

Two recent constructions disprove the conjecture for general networks. Zhang et~al.~\cite{ZLL} use reversible computation to turn a completion-time advantage into a throughput advantage. Braverman and He~\cite{BH} construct a linear code over \(\mathbb F_9\) on a subgraph of the incidence graph of the projective plane \(\mathrm{PG}(2,9)\). The planar case was left open in~\cite{ZLL}. Can coding also outperform routing on a \emph{planar supply graph}? This graph contains only the physical links. Demands specify pairs of vertices.

When all terminals lie on one face of a plane graph, the Okamura--Seymour theorem~\cite{OS} makes the cut inequalities sufficient for fractional routing. They also bound coding. Theorem~5 of Liu et~al.~\cite{LQLL} gives equality of the rate regions if at most three faces can be marked in one embedding so that each demand has both ends on a common marked face. In the family \(G_m\) below, every face has length four in every plane embedding. Each demand in \(G_m\) spans at least three hops, so none has both ends on a common face.

We exhibit a strict coding gain on planar graphs and give exact routing rates and coding capacities for two infinite families. Routing uses real path weights. Coding uses a fixed causal schedule, and capacity is the supremum of finite-block rates.

\begin{theorem}\label{thm:main}
For each integer \(m\ge 2\) there is a simple connected bipartite planar graph \(G_m\) with \(8m+3\) vertices and \(16m+2\) edges of positive integer capacities. For \(k=6m^2+2m\) independent unicasts with distinct ordered endpoint pairs, the optimal common fractional routing rate and the common coding capacity satisfy
\begin{equation}\label{eq:rates}
 \flow=1-\frac{m-2}{4m(6m+1)},\qquad \code=1.
\end{equation}
For each \(n\ge1\) a fixed causal schedule delivers \(n\) symbols of every message in \(n+3\) rounds, with zero error. The local maps are additive over every nontrivial finite abelian group and linear over every finite field.
\end{theorem}

\begin{figure*}[t]
\centering
\includegraphics[width=.97\linewidth]{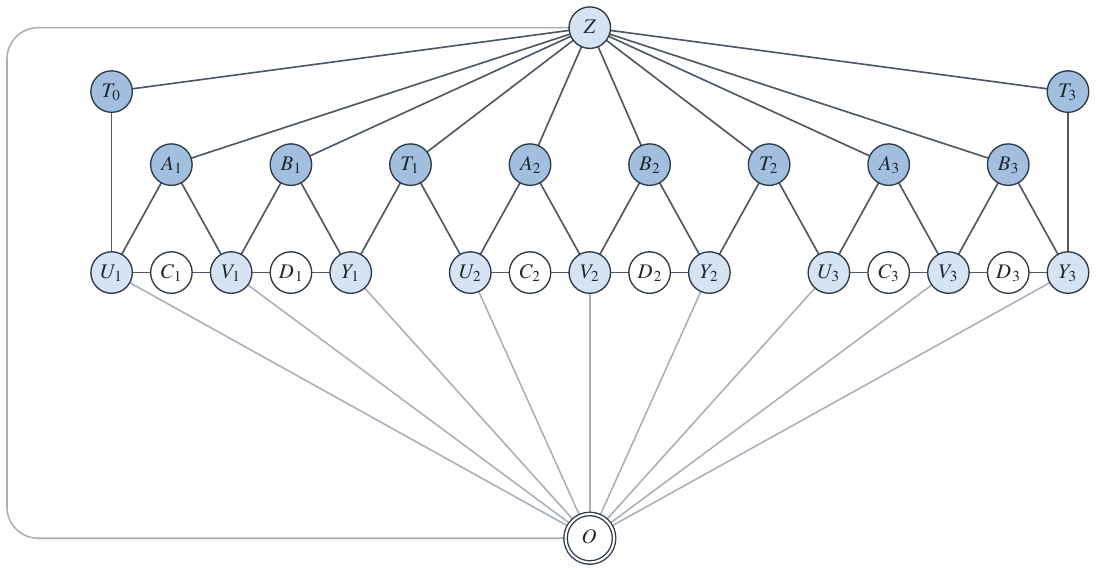}
\caption{The 27 vertices and 50 edges of \(G_3\). The double circle marks the hub \(O\). The near vertices \(Z,U_i,V_i,Y_i\) are lightly shaded. The ten darker vertices \(A_i,B_i,T_j\) send the first two entries of each completed list to \(Z\). The outer edge joins \(O\) to \(Z\). Adjacent fans share \(T_1=R_1=L_2\) and \(T_2=R_2=L_3\). Table~\ref{tab:edges} gives the capacities.}\label{fig:network}
\end{figure*}

\noindent
The two rates agree for \(m=2\) and differ for every \(m\ge3\).
The first strict example in this family, \(G_3\), is shown in Fig.~\ref{fig:network}. Its 60 messages can be served simultaneously at
\begin{equation}\label{eq:finite}
 \frac{682}{685}>\frac{227}{228},
 \qquad 682\cdot228-685\cdot227=1 .
\end{equation}
Table~\ref{tab:certs} also gives the first strict example \(F_3\) in our second family and a smaller graph \(J\) on 25 vertices. In \(J\) some pairs carry two independent messages.

The largest gap in~\eqref{eq:rates} is \(1/200\) at \(m=4\). Indeed, the bound \(1-\flow\le1/200\) reduces to \((m-4)(6m-25)\ge0\) for integers \(m\ge2\).

What is the least treewidth that permits a linear coding gain? We can answer this over all undirected supply graphs.

\begin{theorem}\label{thm:width}
Fix any finite field. On every undirected supply graph of treewidth at most two, fractional routing attains every common rate achieved by a fixed-schedule zero-error vector-linear code over that field. At treewidth three a strict coding gain is possible even on a simple bipartite planar graph with unit edge capacities and pairwise distinct terminal leaves.
\end{theorem}

Section~\ref{sec:consequences} proves Theorem~\ref{thm:width}. Its converse at width two uses linearity. The capacity bounds for our examples allow nonlinear coding.

Lean~\cite{Lean4} verifies Theorem~\ref{thm:width} and the three finite binary separations.\footnote{The Lean development is available at \url{https://github.com/iqua/li-li-conjecture}. OpenAI's GPT-6.3 Astra assisted in developing the proofs and the Lean code.} Appendix~\ref{sec:checking} describes the scope.

\begin{table}[tb]
\centering
\caption{The three finite examples. In each column the routing and the code use the same capacities and demands. Every vertex is a terminal except \(O,\nf4,\nf6,\nf8\) in \(J\), \(O,Z\) in \(G_3\) and \(O,Z,V_1,V_2,V_3\) in \(F_3\).}\label{tab:certs}
\plate{3.8pt}
\begin{tabular}{@{}lrrr@{}}
\toprule
Quantity & \(J\) & \(G_3\) & \(F_3\)\\
\midrule
Vertices / edges & \(25/44\) & \(27/50\) & \(29/52\)\\
Terminal vertices & 21 & 25 & 24\\
Independent messages & 68 & 60 & 72\\
Distinct ordered pairs & 44 & 60 & 66\\
Extra scalar entries, \(\chi\) & 8 & 6 & 6\\
Retained references, \(\rho\) & 17 & 13 & 13\\
Sum of demand distances, \(\HH\) & 252 & 228 & 276\\
Transmissions in a batch, \(\CC\) & 251 & 227 & 275\\
\midrule
Optimal routing rate & \(251/252\) & \(227/228\) & \(275/276\)\\
Bits per demand / rounds & \(754/757\) & \(682/685\) & \(826/829\)\\
Coding capacity & 1 & 1 & 1\\
\bottomrule
\end{tabular}
\end{table}

\begin{figure*}[t]
\centering
\includegraphics[width=.87\linewidth]{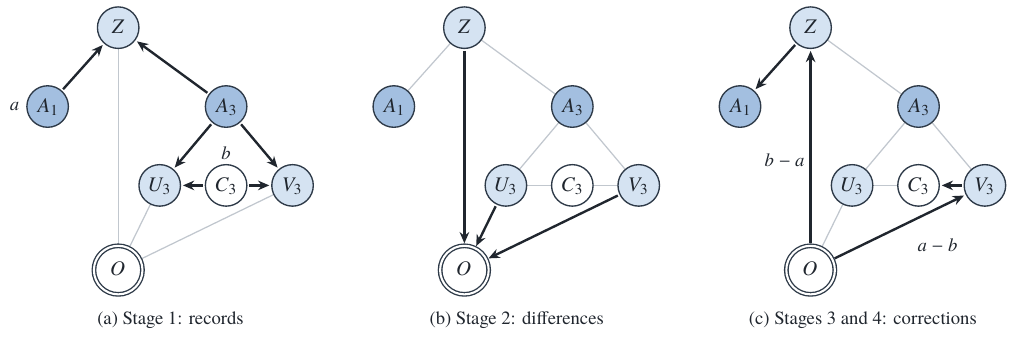}
\caption{One exchange in \(G_3\), on the seven vertices and nine links that it uses. Vertex \(A_1\) holds \(a\) for \(C_3\), and \(C_3\) holds \(b\) for \(A_1\). (a)~\(A_1\) and \(A_3\) send two entries of their completed lists to \(Z\), while \(A_3\) and \(C_3\) send one record each to \(U_3\) and to \(V_3\). (b)~Each near vertex keeps one arrival as a reference and reports differences to \(O\). (c)~The hub sends \(a-b\) toward \(C_3\) and \(b-a\) toward \(A_1\). Each destination adds its own input. Section~\ref{sec:code} gives the identities.}\label{fig:exchange}
\end{figure*}

\subsection{Where the saving occurs}\label{sec:idea}

Every message in \(G_3\) has a shortest path through a common vertex \(O\). Getting each of the 60 symbols to \(O\) separately costs \(120\) edge uses. The remaining distances from \(O\) to the destinations sum to \(108\). Thus every fractional routing pays at least \(228\) edge uses per unit of common rate, including routings that avoid \(O\).

For one batch the code sends 66 symbols in its first stage. The receivers keep 13 as references and send 53 differences to \(O\) in the second stage. These stages cost \(119\) uses. The last two still cost \(108\). How can \(O\) help deliver 60 independent symbols when it has received only 53?

To deliver \(a\) to a vertex that knows \(b\), the hub sends \(a-b\). A parity check completes lists with different missing entries. Local recovery asks how many other coordinates suffice to recover an erased symbol~\cite{LRC}. Here the hub recovers a coordinate of the \emph{difference} of two lists. Over a field this is a span condition on the reports, as in linear network coding~\cite{MR}. Fig.~\ref{fig:exchange} follows two messages through the four stages.

Each extra scalar entry costs one transmission to send and one to report. Each retained reference saves one report. The \(\rho\) references therefore offset the \(\chi\) extra entries with a strict saving when \(\rho>2\chi\) (Section~\ref{sec:criterion}).

With the records and decoder side information fixed, separate encoders in \(G_3\) need 53 reports. A central encoder needs only 51. For independent uniform inputs each individual input remains uniform given all 53 reports.

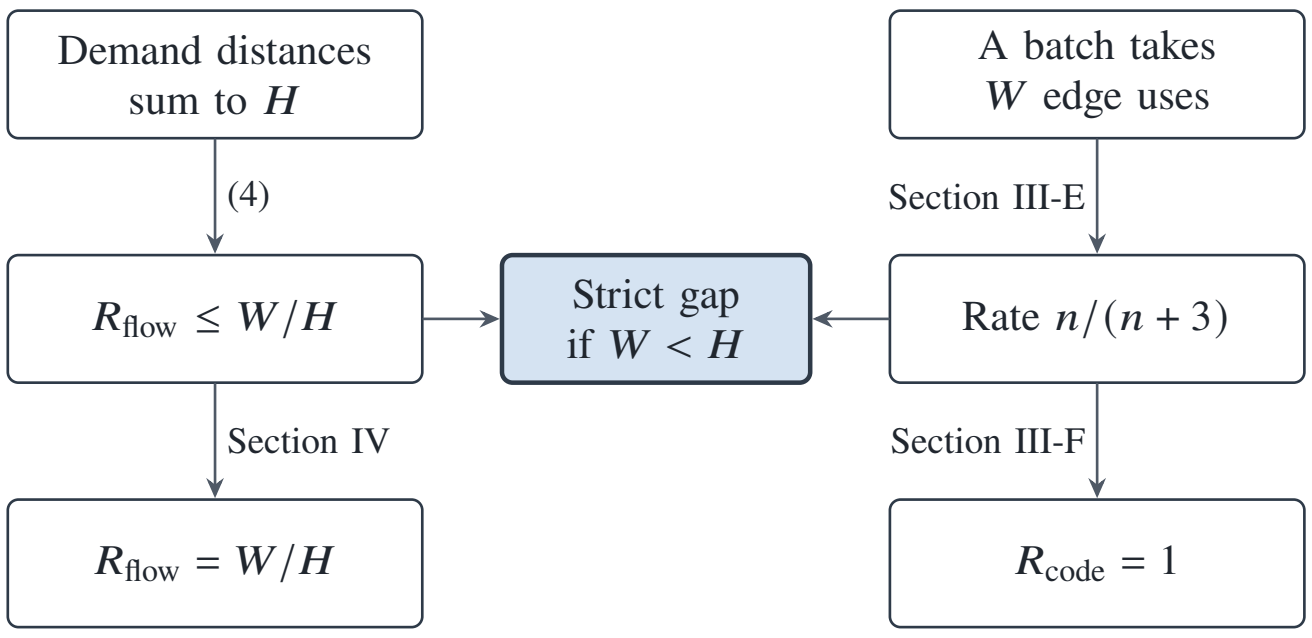
\begin{figure}[tb]
\centering
\begin{tikzpicture}[x=1pt,y=1pt,line cap=round,line join=round,
  fact/.style={draw=line,fill=white,text=ink,line width=.5pt,rounded corners=2pt,
    inner xsep=3.4pt,inner ysep=3.6pt,align=center,minimum width=78pt,
    minimum height=24pt,font=\fontsize{8}{9.4}\selectfont},
  routing/.style={fact},
  coding/.style={fact},
  goal/.style={fact,fill=tint,line width=.85pt,minimum width=58pt},
  why/.style={text=ink,inner sep=2pt,font=\fontsize{7}{8}\selectfont},
  then/.style={draw=wire,line width=.5pt,-{Stealth[length=3.8pt,width=3.3pt]}}]
\node[routing] (dist)  at (0,0)    {Demand distances\\sum to \(\HH\)};
\node[routing] (upper) at (0,-46)  {\(\flow\le\CC/\HH\)};
\node[routing] (exact) at (0,-92)  {\(\flow=\CC/\HH\)};
\node[coding] (batch) at (166,0)  {A batch takes\\\(\CC\) edge uses};
\node[coding] (rate)  at (166,-46){Rate \(n/(n+3)\)};
\node[coding] (cap)   at (166,-92){\(\code=1\)};
\node[goal] (gap)   at (83,-46) {Strict gap\\if \(\CC<\HH\)};
\draw[then] (dist) -- node[why,right] {\eqref{eq:dual}} (upper);
\draw[then] (upper) -- node[why,right] {Section~\ref{sec:flow}} (exact);
\draw[then] (batch) -- node[why,left] {Section~\ref{sec:timing}} (rate);
\draw[then] (rate) -- node[why,left] {Section~\ref{sec:cut}} (cap);
\draw[then] (upper) -- (gap);
\draw[then] (rate) -- (gap);
\end{tikzpicture}%
\caption{Proof of Theorem~\ref{thm:main}. Lemma~\ref{lem:distance} gives the sum \(\HH\) of demand distances and the sum \(\CC\) of edge capacities. The top two rows suffice for a strict gap when \(m\ge3\) by Proposition~\ref{prop:batch}. The bottom row establishes both optima.}\label{fig:roadmap}
\end{figure}

Fig.~\ref{fig:roadmap} outlines the proof in Sections~\ref{sec:graph}--\ref{sec:flow}. Section~\ref{sec:variant} gives the second family, Section~\ref{sec:reports} proves the reporting bounds, and Section~\ref{sec:compact} constructs \(J\).

\subsection{Model and notation}\label{sec:model}

Let \(G=(V,E)\) be a finite undirected graph with edge capacities \(c_e\) and \(k\ge1\) ordered demands \((s_j,t_j)\), \(s_j\ne t_j\). A fractional routing of common rate \(r\) assigns each demand nonnegative real weights totaling at least \(r\) on simple paths between its endpoints. Repeated pairs count separately. The total weight on \(e\) in both directions is at most \(c_e\). Removing cycles shows that walks give the same optimum \(\flow\).

A code of rate \(B/T\) delivers \(B\) symbols per demand in \(T\) rounds, correctly on all \(q^{kB}\) inputs over an alphabet of size \(q\ge2\). A public schedule fixes times and directions independently of the data. Each edge carries at most \(c_e\) symbols per round in total. A vertex may use its own source messages and symbols received in strictly earlier rounds. Memory and computation are free. The supremum \(\code\) allows nonlinear coding. In a vector-linear code each symbol is a field element, and transmissions are linear combinations of the available symbols.

For unit edge lengths, put
\begin{equation}\label{eq:distance}
 \HH=\sum_{j=1}^{k}\dist_G(s_j,t_j),\qquad
 \CC=\sum_{e\in E}c_e .
\end{equation}
Summing the loads of a routing over all edges counts every path once per hop. Therefore
\begin{equation}\label{eq:dual}
 r\HH\le\sum_{e\in E}\operatorname{load}(e)\le\CC .
\end{equation}

\subsection{A criterion for a strict gap}\label{sec:criterion}

\begin{proposition}\label{prop:batch}
Suppose a fixed, causal, zero-error schedule delivers one symbol per demand in \(s\) stages. Count a transmission of one symbol over one edge as one use. If the entire batch uses each edge \(e\) at most \(c_e\) times in both directions combined, then for every \(n\ge1\)
\[
 \flow\le\CC/\HH,\qquad \code\ge\frac{n}{n+s-1}.
\]
If \(\CC<\HH\), choosing \(n\) with \(n(\HH-\CC)>(s-1)\CC\) gives a strict gap at finite block length.
\end{proposition}
\begin{proof}
Use~\eqref{eq:dual} for routing. Give each use of \(e\) in a batch a distinct slot on \(e\). Schedule stage \(j\) of batch \(b=0,\ldots,n-1\) in round \(b+j\). Each slot serves at most one batch per round, and all earlier stages of that batch have finished. The last round is \(n+s-1\). Comparing rates gives the claim.
\end{proof}

\idea{Applying the criterion}
In \(G_m,F_m,J\) every source is two hops from \(O\) and every demand has a shortest path through \(O\). The sources send \(k+\chi\) local entries over one edge each. Their neighbors retain \(\rho\) references and send each remaining entry minus a local reference to \(O\). For each message the hub computes a correction that the destination can undo with local information. The reports cost \(k+\chi-\rho\) uses and delivery along shortest paths from \(O\) costs \(\HH-2k\). Assigning each edge exactly the slots it uses gives
\begin{equation}\label{eq:rule}
 \HH-\CC=\rho-2\chi .
\end{equation}
To check decodability, let \(\Phi\) and \(D\) map the inputs to the reports and the required corrections, respectively. The hub can compute \(D\) precisely when equal reports imply equal corrections. For additive maps this is \(\ker\Phi\subseteq\ker D\). We give explicit formulas below.

\section{A planar family of supply graphs}\label{sec:graph}

Put \(h=m-1\) and let \([m]=\{1,\ldots,m\}\). Write \(i^+\) for the cyclic successor of \(i\) in \([m]\). The graph consists of \(m\) fans arranged in a line. They share the vertices \(O\) and \(Z\). In fan \(i\) introduce near vertices \(U_i,V_i,Y_i\) and far vertices \(A_i,B_i,C_i,D_i\). Also introduce \(m+1\) far vertices \(T_0,\ldots,T_m\). Write
\[
 L_i=T_{i-1},\qquad R_i=T_i .
\]
The name \(L_i\) or \(R_i\) specifies a role in a particular fan. The identification \(R_i=L_{i+1}\) applies only for \(i<m\). In particular \(T_0\) and \(T_m\) are distinct. The two sides of the bipartition include \(Z\) on the near side and \(O\) on the far side.

\begin{table}[tb]
\centering
\caption{The undirected links of \(G_m\). Capacities follow the order of the neighbors.}\label{tab:edges}
\plate{4.2pt}
\begin{tabular}{@{}llll@{}}
\toprule
Far role & Neighbors & Capacities & \(m=3\)\\
\midrule
\(A_i\)& \(Z,U_i,V_i\) & \(2h+1,1,1\)& \(5,1,1\)\\
\(B_i\)& \(Z,V_i,Y_i\) & \(2h+1,1,1\)& \(5,1,1\)\\
\(C_i\)& \(U_i,V_i\) & \(1,3h+1\)& \(1,7\)\\
\(D_i\)& \(V_i,Y_i\) & \(3h+1,1\)& \(7,1\)\\
\(L_i\)& \(Z,U_i\)& \(h,2\)& \(2,2\)\\
\(R_i\)& \(Z,Y_i\)& \(h,2\)& \(2,2\)\\
\midrule
\(O\)& \(U_i,V_i,Y_i\)& \(4,6m-1,4\)& \(4,17,4\)\\
\(O\)& \(Z\) (once)& \(2(3m-1)h+2m\)& \(38\)\\
\bottomrule
\end{tabular}
\end{table}

Table~\ref{tab:edges} lists all links. At \(T_i\) for \(0<i<m\), the two contributions of \(h\) on \(ZT_i\) form one edge of capacity \(2h\). Call an edge incident to \(O\) a \emph{spoke} and every other edge an \emph{incidence}. Counting the vertices gives \(2+7m+(m+1)=8m+3\). The \(17m+1\) entries in the neighbor lists count \(m-1\) links twice, leaving \(16m+2\) edges.

\begin{lemma}\label{lem:embedded}
The graph \(G_m\) is simple, connected, and planar. In every plane embedding its faces are quadrilaterals.
\end{lemma}
\begin{proof}
Place the near vertices on a circle in the cyclic order
\[
 Z,U_1,V_1,Y_1,\ldots,U_m,V_m,Y_m .
\]
In one disk draw guide triangles with apex \(Z\) and bases joining consecutive vertices in the list after \(Z\). Put \(A_i\) inside \(ZU_iV_i\) and \(B_i\) inside \(ZV_iY_i\). Put \(T_i\), for \(0<i<m\), inside \(ZY_iU_{i+1}\). Join each interior vertex to the corners of its triangle. Place \(C_i,D_i\) on the respective sides \(U_iV_i,V_iY_i\), and \(T_0,T_m\) on \(ZU_1,Y_mZ\). Join each of these vertices to the two ends of its side and erase the guides. Place \(O\) in the other disk on the sphere and connect it to all near vertices.

This draws precisely the connected simple graph of Table~\ref{tab:edges}. Every edge lies on a four-cycle through \(O\) because each other far vertex has at least two distinct neighbors. In particular there are no bridges. Bipartiteness gives facial length at least four. Since \(|E|=2|V|-4\), Euler's formula gives average facial length four in every embedding.
\end{proof}

\subsection{The independent demands}

For each \(i\) define two lists of senders
\[
 \PX_i=\{A_i,B_i,L_i\},\qquad
 \QX_i=\{A_i,B_i,R_i\}.
\]
For \(S\in\PX_i\), each \(p_{S,j}\) with \(j\ne i\) is an independent symbol for \(C_j\). For \(S\in\QX_i\), each \(q_{S,j}\) with \(j\ne i\) is an independent symbol for \(D_j\). A sender in both lists has separate inputs for the two lists. We call these the \emph{indexed} messages. Table~\ref{tab:demands} specifies all messages, suppressing the current fan index on source names and local symbols.

\begin{table}[tb]
\centering
\caption{One batch of demands in fan \(i\). The first two rows range over all \(j\ne i\).}\label{tab:demands}
\plate{4pt}
\begin{tabular}{@{}llll@{}}
\toprule
Source & Symbol & Destination & Count\\
\midrule
\(S\in\PX_i\) & \(p_{S,j}\) & \(C_j\) & \(3h\)\\
\(S\in\QX_i\) & \(q_{S,j}\) & \(D_j\) & \(3h\)\\
\(A,B\) & \(x_A,x_B\) & \(Y_i,U_i\) & 2\\
\(L,R\) & \(v_L,v_R\) & \(V_i,V_i\) & 2\\
\(C\) & \(v_C,p_C\) & \(R_i,A_{i^+}\) & 2\\
\(D\) & \(v_D,q_D\) & \(L_i,B_{i^+}\) & 2\\
\bottomrule
\end{tabular}
\end{table}

Each row with two symbols pairs the entries in order. In particular \(p_C\) and \(q_D\) are new inputs. At \(T_i=R_i=L_{i+1}\), the right role sends a \(q\)-list and the left role a \(p\)-list. Their respective \(v\)-messages go to \(V_i\) and \(V_{i+1}\). Thus all ordered pairs are distinct, and all
\[
 k=m(6h+8)=6m^2+2m
\]
input symbols can vary independently. Only the last two rows of Table~\ref{tab:demands} use cyclic successors.

\begin{lemma}\label{lem:distance}
Every demand has a shortest path through \(O\). Exactly \(4m\) demands have distance three, and the others have distance four. Consequently
\begin{equation}\label{eq:hw}
 \HH=24m^2+4m,\qquad \CC=24m^2+3m+2 .
\end{equation}
\end{lemma}
\begin{proof}
All sources are far vertices different from \(O\). The four near destinations per fan are nonneighbors of their respective sources. Each such pair has distance three by bipartiteness and the path through \(O\).

For a far pair, it suffices to check that its endpoints have disjoint neighborhoods. A sender \(A_i\) or \(B_i\) has no common neighbor with \(C_j\) or \(D_j\) when \(j\ne i\). The extra neighbor that \(L_i\) can acquire by identification is \(Y_{i-1}\), adjacent to no \(C_j\). Likewise the extra neighbor of \(R_i\) is a \(U\)-vertex, adjacent to no \(D_j\). This proves the assertion for indexed messages. The neighbors of \(C_i\) are \(U_i,V_i\), both absent from the neighborhood of \(R_i\). Those of \(D_i\) are \(V_i,Y_i\), both absent from the neighborhood of \(L_i\). Finally \(C_i,D_i\) have no edge to \(Z\) and the remaining targets are in the next fan. A far pair thus needs at least four hops. Taking one incidence at each end and two spokes attains four.

It follows that \(\HH=3(4m)+4(k-4m)\). The incidence capacities in each fan sum to \(2(2h+3)+2(3h+2)+2(h+2)=12h+14\). The three local spokes contribute \(6m+7\) per fan, and the last row of Table~\ref{tab:edges} contributes \(2(3m-1)h+2m\) once. Adding gives~\eqref{eq:hw}.
\end{proof}

By Lemma~\ref{lem:embedded}, any two vertices on a common face are at distance at most two. Lemma~\ref{lem:distance} therefore places every demand outside the common-face condition. Equations~\eqref{eq:dual} and~\eqref{eq:hw} give the upper bound on \(\flow\) in Theorem~\ref{thm:main}.

\section{Coding by comparing local records}\label{sec:code}

Fix a nontrivial finite abelian group \(\grp\), written additively. All differences below are ordered. In the binary case addition and subtraction both mean XOR.

\subsection{Aligning the missing coordinates}

For \(S\in\PX_i\) complete the list of its \(h\) independent symbols to an \(m\)-tuple by setting
\begin{equation}\label{eq:parity}
 p_{S,i}=-\sum_{j\ne i}p_{S,j}.
\end{equation}
For \(S\in\QX_i\) use the same rule for \(q\). The added symbol is computed at the source and carries no new demand. For example, a \(p\)-sender in fan 2 of \(G_3\) has independent coordinates \(p_{S,1}=a\) and \(p_{S,3}=b\). It forms \((a,-a-b,b)\) and sends the first two coordinates to \(Z\). This also works for a sender in fan 1 or 3, even though a different entry is computed there.

The key property of~\eqref{eq:parity} is that the difference of two completed lists again sums to zero. Its first \(h\) entries determine its last entry. Thus \(O\) can compare any two lists at any specified coordinate, provided it receives the differences of the first \(h\) entries.

\subsection{The first two stages}

\idea{Stage 1}
Every \(p\)-sender sends the first \(h\) entries of its completed \(p\)-list to \(Z\), and every \(q\)-sender does the same for its \(q\)-list. There are \(3m\) lists of each type.

Fix fan \(i\) and omit its index locally. For a sender with a \(p\)-list write \(p_S=p_{S,i}\), and use \(q_S=q_{S,i}\) for a sender with a \(q\)-list. Retain \(p_C,q_D\) for the two raw inputs in Table~\ref{tab:demands}. Define
\begin{align}
 v_A&=x_A-q_A,& v_B&=x_B-p_B,\label{eq:v}\\
 u_S&=v_S+p_S && (S=A,L,C),\label{eq:u}\\
 y_S&=v_S+q_S && (S=B,R,D).\label{eq:y}
\end{align}
The remaining \(v\)-values, \(v_L,v_R,v_C,v_D\), are independent inputs. Every right-hand side above is local to the indicated sender. In the same first stage the senders deliver these scalar records, in the displayed order,
\begin{equation}\label{eq:records}
\begin{array}{c@{\quad}l}
 U_i & u_A,\ u_L,\ u_C\\
 V_i & v_A,\ v_B,\ v_C,\ v_D\\
 Y_i & y_B,\ y_R,\ y_D .
\end{array}
\end{equation}

\idea{Stage 2}
At each of \(U_i,V_i,Y_i\) keep the first record \(b\) and send \(a-b\) to \(O\) for every subsequent record \(a\). At \(Z\) apply this rule separately to the \(p\)-lists and \(q\)-lists of length \(h\), in a fixed order. Within each family of records, \(O\) can form \(a-a'\) by subtracting two reports, treating the report for the reference as zero.

\begin{lemma}\label{lem:differences}
The stage-2 reports suffice for \(O\) to compute all differences \(v_S-v_{S'}\) within each fan. For any \(p\)-sender \(S\), the hub can compute \(p_{S,i}-p_{C_i}\). For any \(q\)-sender \(S\), it can compute \(q_{S,i}-q_{D_i}\).
\end{lemma}
\begin{proof}
At \(V_i\) the reports compare \(v_A,v_B,v_C,v_D\). The other two values enter through
\begin{align}
 v_L-v_A&=(u_L-u_A)-(p_L-p_A),\label{eq:left}\\
 v_R-v_B&=(y_R-y_B)-(q_R-q_B).\label{eq:right}
\end{align}
The first differences on the right come from \(U_i,Y_i\), respectively, and the second from \(Z\) by~\eqref{eq:parity}. These comparisons connect all six values.

For the indexed symbols, still suppressing the fan index on \(A,B,C,D\), the required identities are
\begin{align}
 p_{S,i}-p_C
 &= (p_{S,i}-p_A)+(u_A-u_C) \notag\\
 &\hspace{6.5em}-(v_A-v_C),\label{eq:pcompare}\\
 q_{S,i}-q_D
 &= (q_{S,i}-q_B)+(y_B-y_D) \notag\\
 &\hspace{6.5em}-(v_B-v_D).\label{eq:qcompare}
\end{align}
The terms in~\eqref{eq:pcompare} are comparisons at \(Z,U_i,V_i\), respectively. Equation~\eqref{eq:qcompare} uses \(Z,Y_i,V_i\) instead. Substituting~\eqref{eq:u} and~\eqref{eq:y} proves both identities.
\end{proof}

\subsection{The last two stages}

In stage 3 the hub sends one difference per requested symbol. If the destination is far, a near vertex receives the difference on its spoke and forwards it unchanged in stage 4. In every case the destination adds its own term to recover the requested symbol.

\idea{Near destinations}
Send \(x_A-y_B\) to \(Y_i\) and \(x_B-u_A\) to \(U_i\). The hub computes these as
\[
 (v_A-v_B)+(q_A-q_B),\qquad
 (v_B-v_A)+(p_B-p_A),
\]
respectively. Send \(v_L-v_A\) and \(v_R-v_A\) to \(V_i\). The three destinations retained \(y_B,u_A,v_A\) in stage 1.

\idea{Indexed messages}
For each \(S\) from a different fan with a \(p\)-message for \(C_i\), forward~\eqref{eq:pcompare} via \(V_i\) to \(C_i\). Likewise forward~\eqref{eq:qcompare} via \(V_i\) to \(D_i\) for each required \(q\)-message. The destinations have the terms \(p_C\) and \(q_D\) as inputs. Each receives \(3h\) differences.

\idea{The four inputs at \(C_i,D_i\)}
Send \(v_C-v_R\) via \(Y_i\) to \(R_i\) and \(v_D-v_L\) via \(U_i\) to \(L_i\). For the other two inputs, reverse the comparisons already used for indexed messages. With \(A'=A_{i^+}\) and \(B'=B_{i^+}\), send
\begin{equation}\label{eq:back}
 p_C-p_{A',i}\quad\text{and}\quad q_D-q_{B',i}
\end{equation}
via \(Z\) to \(A'\) and \(B'\), respectively. Each subtracted term is an independent input at the destination because \(i^+\ne i\). This completes the decoding of every symbol.

\idea{An exchange in \(G_3\)}
Consider \(a=p_{A_1,3}\) at \(A_1\) and \(b=p_{C_3}\) at \(C_3\), as in Fig.~\ref{fig:exchange}. Each vertex wants the other's input. Their comparison uses the third coordinate, even though \(Z\) received only coordinates one and two. The hub computes
\begin{align*}
 a-b={}&-\sum_{j=1}^{2}(p_{A_1,j}-p_{A_3,j})\\
       &+(u_{A_3}-u_{C_3})-(v_{A_3}-v_{C_3}).
\end{align*}
The sum with its minus sign equals \(a-p_{A_3,3}\) by parity. The last two differences add \(p_{A_3,3}-b\). The hub sends \(a-b\) along \(O,V_3,C_3\) and \(b-a\) along \(O,Z,A_1\). Both deliveries are paid for, a total of four edge uses after the comparison. Each receiver adds its own input.

\subsection{What the hub learns}\label{sec:kernel}

One can describe exactly how 53 reports suffice in the 60-message example. Write \(q=|\grp|\), and let \(\Phi\) be the additive map from the \(k\) inputs of one batch to all the reports received by \(O\) in stage 2.

\begin{lemma}\label{lem:kernel}
Each attainable value of \(\Phi\) is consistent with exactly \(q^{3m-2}\) input tuples. If the inputs are independent and uniform, every individual input remains uniform given the reports.
\end{lemma}
\begin{proof}
It suffices to describe the kernel, since every nonempty fiber is a translate of it. When the reports are zero, the completed \(p\)-lists must all be the same zero-sum vector \(P\), and the completed \(q\)-lists a second zero-sum vector \(Q\). By Lemma~\ref{lem:differences}, all six \(v\)-values in fan \(i\) are equal to some \(t_i\). The same lemma gives \(p_{C_i}=P_i\) and \(q_{D_i}=Q_i\). Finally,
\[
 x_{A_i}=t_i+Q_i,\qquad x_{B_i}=t_i+P_i .
\]
These rules specify every input. Conversely, choose \(P,Q\) of sum zero and \(t_1,\ldots,t_m\) arbitrarily. Assigning the inputs as above makes the three sets of scalar records in~\eqref{eq:records} constant within each row, with values \(t_i+P_i,t_i,t_i+Q_i\), respectively. All reports vanish. This leaves \(2(m-1)+m\) freely chosen symbols. Each input coordinate takes every value equally often on this set, since \(m\ge2\) and any one coordinate of a zero-sum vector can vary freely.
\end{proof}

For \(G_3\), the \(q^{60}\) input tuples therefore give exactly \(q^{53}\) different reports at \(O\). The hub determines every required difference even though it cannot determine a single input. The local terms in the decoding formulas account for the remaining uncertainty.

\subsection{Capacity and timing}\label{sec:timing}

\begin{table}[tb]
\centering
\caption{Shared edge uses for one batch.}\label{tab:bill}
\plate{4.5pt}
\begin{tabular}{@{}llrr@{}}
\toprule
Stage & Task & General count & \(m=3\)\\
\midrule
1 & Local records & \(6mh+10m\) & 66\\
2 & Differences & \(2(3m-1)h+7m\) & 53\\
3 & Corrections & \(k\) & 60\\
4 & Relays & \(k-4m\) & 48\\
\midrule
 & Total & \(24m^2+3m+2\) & 227\\
\bottomrule
\end{tabular}
\end{table}
Table~\ref{tab:bill} counts the transmissions per batch. To check the individual edges, first consider the spokes. Each of \(OU_i,OY_i\) carries two reports toward \(O\), one local answer and one relay away from \(O\). On \(OV_i\) the split is three reports against \(2+6h\) answers. On \(OZ\) it is \(2(3m-1)h\) reports against \(2m\) answers.

Among the incidences, \(A_iZ,B_iZ\) each carry \(2h\) symbols toward \(Z\) and one back. Each boundary role contributes \(h\) toward \(Z\). Its other edge carries one symbol in each direction. Each of \(C_iV_i,D_iV_i\) carries one record and \(3h\) returning answers. All other incidences carry just one record. These sums give exactly the capacities in Table~\ref{tab:edges}.

Proposition~\ref{prop:batch} now applies with \(s=4\). For example, in round \(t\) the link \(C_iV_i\) of \(G_3\) carries one bit from \(C_i\) for batch \(t-1\) and six bits toward \(C_i\) for batch \(t-4\). Omit terms for batches outside the range. Even with the overlap, both directions together fit in seven slots. The last physical transmission is in round \(n+3\), proving the asserted achievable rate. It exceeds \(\CC/\HH\) precisely when
\begin{equation}\label{eq:threshold}
 n(m-2)>3\CC .
\end{equation}

\idea{Why three fans suffice}
The first stage sends \(k+2m\) scalar entries. Each \(A_i,B_i\) has \(2h+1\) inputs and sends \(2h+2\) entries. Every other sender sends as many entries as it has inputs. Hence \(\chi=2m\), even though the sources complete \(6m\) lists. We keep one reference at each \(U_i,V_i,Y_i\) and two length-\(h\) references at \(Z\), giving \(\rho=3m+2h\). The net saving in~\eqref{eq:rule} is
\begin{equation}\label{eq:saving}
 (3m+2h)-4m=m-2 .
\end{equation}
At \(m=2\) the saving is zero. At \(m=3\) it is one, and~\eqref{eq:threshold} first holds at \(n=3\cdot227+1=682\).

\subsection{Coding upper bound}\label{sec:cut}

The singleton cut at \(C_i\) has capacity \(3h+2\). There are \(3h\) incoming demands and two outgoing demands. Fix all inputs on the receiving side of a cut and let that side cooperate freely. Its view is determined by its fixed inputs and the symbols sent toward it. To recover \(d\) independent incoming messages of \(B\) symbols each, at least \(dB\) symbols must enter. Applying this argument separately to both sides gives
\[
 (3h+2)B\le (3h+2)T.
\]
This bounds even nonlinear codes. Together with the pipeline it proves \(\code=1\).

The same upper bound holds for vanishing joint error with independent uniform inputs. If \(a\) symbols enter one side, the probability of correctly recovering its \(d\) incoming messages is at most \(q^{a-dB}\), by counting received strings with its own inputs fixed. If \(P\) is the joint success probability, multiplying the bounds for the two sides gives \(P^2\le q^{(3h+2)(T-B)}\). Thus \(P\to1\) precludes a limiting rate above one.

\section{An optimal fractional routing}\label{sec:flow}

To attain the distance bound~\eqref{eq:dual}, every positive-weight path must be shortest and every edge must be saturated. Routing everything through \(O\) would leave some incidence capacity unused. We first prescribe exactly how much traffic bypasses \(O\). A local counting argument then routes the remainder.

\subsection{Completing a partial flow}

For a vertex \(w\ne O\), let \(I_w\) be the sum of its incidence capacities. Let \(d_w\) count its demand endpoints, including multiplicity. For a near vertex \(w\) write \(s_w=c_{wO}\). Fix a target rate \(r\). Suppose some traffic has been assigned to shortest paths avoiding \(O\), with no demand assigned more than \(r\) and no edge overloaded. Let \(a_w\) be the total weight of \emph{internal} visits at a far vertex \(w\ne O\), and \(b_w\) the total weight of \emph{all} visits at a near vertex \(w\), including paths ending there.

\begin{lemma}\label{lem:completion}
The partial flow can be completed through \(O\), saturating every edge, if
\begin{align}
 2a_w &= I_w-rd_w &&\text{at each far \(w\ne O\)},\label{eq:far}\\
 2b_w &= I_w+rd_w-s_w &&\text{at each near \(w\)}.\label{eq:near}
\end{align}
\end{lemma}
\begin{proof}
At a far vertex each internal visit uses two incidences and each endpoint uses one. Equation~\eqref{eq:far} says that the free incidence capacity equals the remaining demand endpoint volume. Take the remaining endpoints in any order and fill the free incidences at that vertex one by one.

At a near vertex count an incidence end or a local demand endpoint as one end. A path of the partial flow consumes two ends on each visit, including a visit on which it terminates. By~\eqref{eq:near} the remaining ends have total volume \(s_w\). Assign each such end to the spoke \(wO\).

For each remaining demand, pair pieces of its two endpoint assignments until both are exhausted. At each step use the smaller of the two available amounts, and join the pieces through \(O\). By Lemma~\ref{lem:distance} the two ends cannot use the same near vertex, so the resulting paths are simple and shortest. This procedure preserves integral amounts whenever the capacities, demand volumes and initial path weights are integral in a common unit.
\end{proof}

\subsection{Five paths and their reflections}

Set
\begin{equation}\label{eq:e}
 \dd=\frac{m-2}{4m(6m+1)},\qquad r=1-\dd .
\end{equation}
Table~\ref{tab:targets} gives the values required by~\eqref{eq:far} and~\eqref{eq:near}. At a joined vertex add the entries for its two roles.

\begin{table}[tb]
\centering
\caption{Required visits by paths avoiding \(O\). Counts at \(Z\) are over all fans.}\label{tab:targets}
\plate{4pt}
\begin{tabular}{@{}lllll@{}}
\toprule
Vertex & \(I_w\) & \(d_w\) & \(s_w\) & \(a_w\) or \(b_w\)\\
\midrule
\(A_i,B_i\) & \(2m+1\)& \(2m\)& --- & \((1+2m\dd)/2\)\\
\(C_i,D_i\) & \(3m-1\)& \(3m-1\)& --- & \((3m-1)\dd/2\)\\
\(L_i,R_i\) & \(m+1\)& \(m+1\)& --- & \((m+1)\dd/2\)\\
\midrule
\(U_i,Y_i\)& \(4\)& 1& 4& \((1-\dd)/2\)\\
\(V_i\)& \(6m-2\)& 2& \(6m-1\)& \((1-2\dd)/2\)\\
\(Z\)& \(m(6m-4)\)& 0& \(I_Z-2h\)& \(h\)\\
\bottomrule
\end{tabular}
\end{table}

\begin{figure}[tb]
\centering
\includegraphics[width=\narrowfigure]{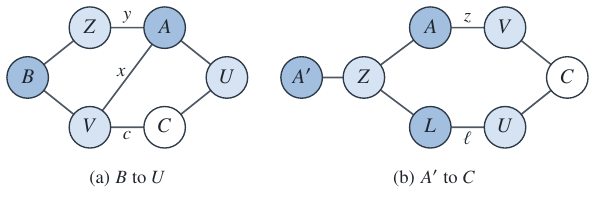}
\caption{The paths that bypass \(O\), before reflection. Each weight is marked on an edge unique to its path within the panel. Unprimed vertices belong to fan \(i\).}\label{fig:paths}
\end{figure}

In each fan write \(A'=A_{i^+}\). Assign the five paths in Table~\ref{tab:paths}, illustrated in Fig.~\ref{fig:paths}, and also their reflections obtained by exchanging
\[
 A\leftrightarrow B,\quad C\leftrightarrow D,\quad
 U\leftrightarrow Y,\quad L\leftrightarrow R .
\]
This exchanges \(A'\) with \(B'\) and fixes \(Z,V\). Apply the reflection to the role names before identifying adjacent roles. The first three paths serve \(x_B\), and the last two serve \(p_{A',i}\). Their reflections serve \(x_A\) and \(q_{B',i}\).

\begin{table}[tb]
\centering
\caption{The partial flow in one half of a fan. The last column is in units of \(1/456\).}\label{tab:paths}
\plate{4.1pt}
\begin{tabular}{@{}llr@{}}
\toprule
Path & Weight & \(m=3\)\\
\midrule
\(B,V,A,U\)       & \(x=1/4-(9m+1)\dd/2\) & 86\\
\(B,Z,A,U\)       & \(y=1/4+5m\dd/2\)     & 129\\
\(B,V,C,U\)       & \(c=(3m-1)\dd/2\)     & 8\\
\(A',Z,A,V,C\)    & \(z=(6m+1)\dd/2\)     & 19\\
\(A',Z,L,U,C\)    & \(\ell=(m+1)\dd/2\)      & 4\\
\bottomrule
\end{tabular}
\end{table}

The weights are nonnegative since \(0\le\dd<1/(24m)\). Substitution gives
\begin{align}
 x+y+z &= (1+2m\dd)/2,  & x+y+c+\ell &= (1-\dd)/2,\notag\\
 x+z+c &= (1-2\dd)/4, & y+z+\ell &= h/(2m).\label{eq:identities}
\end{align}
The last identity uses \((6m+1)\dd=(m-2)/(4m)\).

The internal visits at \(A,C,L\) have weights \(x+y+z,c,\ell\), respectively. The visits at \(U\) total \(x+y+c+\ell\). Both halves together contribute \(2(x+z+c)\) at \(V\), and all fans together contribute \(2m(y+z+\ell)\) at \(Z\). These are precisely the targets in Table~\ref{tab:targets}.

For completeness, \(x+y+c\le1/2\) and \(z+\ell<1/2\), so both demands have enough volume since \(r>1/2\). The incidence loads in one half are
\begin{equation}\label{eq:incidences}
\begin{array}{c|ccc}
 \text{Edge}& AU & AV & AZ\\ \hline
 \text{Load}&x+y&2x+z+c&2y+2z+\ell
\end{array}
\end{equation}
and \(c+\ell,c+z,\ell,\ell\) on \(CU,CV,LU,LZ\), respectively. The load on \(AZ\) includes traffic from \(A\) to the preceding fan. By~\eqref{eq:identities}, \(2x+z+c\le 1/2\) and \(2y+2z+\ell\le h/m\). Each other entry is at most one, including the sum \(2\ell\) on a joined link to \(Z\). All incidence capacities are at least one. Reflected edges satisfy the same inequalities.

Lemma~\ref{lem:completion} now gives a routing at the claimed rate. All weights in Table~\ref{tab:paths} are integral multiples of \(1/(2\HH)\), so the completion can use the same unit. In particular, for \(m=3\) each demand receives \(454\) units of \(1/456\) each. This proves the remaining assertion of Theorem~\ref{thm:main}.

\section{Restrictions on the supply graph}\label{sec:consequences}

\subsection{Unit links and distinct terminals}

\begin{corollary}\label{cor:unit}
There is a simple planar network with 324 vertices and 524 unit-capacity edges in which all 120 terminals of the 60 demands are distinct leaves. Its optimal common routing rate is \(227/228\) and its common coding capacity is one. With 374 vertices and 574 edges the supply can also be bipartite.
\end{corollary}
\begin{proof}
For every edge of capacity \(c\) in \(G_3\), keep one unit edge and add \(c-1\) paths of length two, each with a new middle vertex. These paths can be drawn in a narrow strip along the old edge. The resulting graph has \(27+227-50=204\) vertices and \(50+2(227-50)=404\) edges.

A routing projects to the old graph by combining the loads on the \(c\) paths. Conversely, split traffic on the old edge uniformly over the \(c\) paths. The routing optimum is unchanged. For coding, assign each of the \(c\) slots of that edge its own path. Allow two stages per old stage, with the receiver of a direct transmission waiting one stage. Every new edge is used at most once per batch. As before we may launch one batch per round.

For each demand attach a fresh source leaf and a fresh sink leaf at its two endpoints. These 120 unit edges preserve planarity. A routing restricts to a routing on the core, and any core routing at rate \(227/228\) extends to the leaves. Add one stage at the beginning to inject the messages and one at the end to deliver them. With ten stages the code achieves \(n/(n+9)\), which exceeds \(227/228\) already for \(n=2044\). Each leaf cut gives the upper bound one.

To keep the supply bipartite, subdivide the 50 retained direct edges once each. All core paths replacing a link now have length two. The original vertices form one side of the bipartition and the intermediate vertices and leaves form the other. The same proof and the same ten stages apply.
\end{proof}

\subsection{Treewidth and triangulations}

A tree decomposition assigns a set of vertices, called a bag, to each node of a tree. Every edge has both ends in some bag, and the bags containing any given vertex form a nonempty connected subtree. The treewidth is the minimum, over such decompositions, of the largest bag size minus one.

\begin{proposition}\label{prop:width}
The treewidth of \(G_m\) is three. For every \(m\ge3\) a stacked planar triangulation on the same vertex set also admits a strict separation with positive integer capacities.
\end{proposition}
\begin{proof}
Order the near vertices other than \(Z\) by setting
\[
 (w_{3i-2},w_{3i-1},w_{3i})=(U_i,V_i,Y_i).
\]
Begin with a plane \(K_4\) on \(O,Z,w_1,w_2\). For \(j=3,\ldots,3m\) insert \(w_j\) into the face \(OZw_{j-1}\). Each insertion here and below joins the new vertex to the three corners of the face.

For each consecutive pair \(w_j,w_{j+1}\), the face \(Zw_jw_{j+1}\) is available. Insert \(A_i\) for the pair \(U_i,V_i\), \(B_i\) for \(V_i,Y_i\), and \(T_i\) for \(Y_i,U_{i+1}\) when \(i<m\). Insert \(C_i,D_i\) in the faces \(U_iV_iA_i,V_iY_iB_i\), respectively. Finally insert \(T_0,T_m\) in \(ZU_1A_1,ZY_mB_m\). All the links in Table~\ref{tab:edges} are present.

This construction gives a tree decomposition with bags of size four. Start with the initial clique. At each step attach the new four-vertex bag to the earlier bag that created its face. Each old vertex belonging to the new bag belongs to that parent bag, so its bags remain connected. In the opposite direction, \(G_m\) has a \(K_4\) minor with connected branch sets
\[
 \{O\},\quad \{Z,L_1,B_1\},\quad \{U_1,C_1\},\quad \{V_1\}.
\]
They are pairwise adjacent. Contraction cannot increase treewidth, and the four vertices of a clique must occur together in a bag by the subtree intersection property. This proves the equality.

There are \(3(8m+3)-6-(16m+2)=8m+1\) extra edges in the triangulation. Each joins vertices at distance two in \(G_m\). Two near vertices share \(O\), and the other new links join far vertices sharing a near neighbor. Assign length two to each extra edge and length one to each old edge. Replacing each new edge by two old hops shows that all demand distances are preserved.

Set \(s=16m+3\), give the new edges unit capacity and multiply the old capacities by \(s\). Summing the loads with the indicated lengths as in~\eqref{eq:dual} now gives
\[
  r\HH\le s\CC+2(8m+1)<s\HH ,
\]
since \(s(\HH-\CC)=s(m-2)>16m+2\). Running \(s\) copies of the original code in parallel gives rates approaching \(s\), proving the strict separation.
\end{proof}

\subsection{The least treewidth for a linear coding gain}

For single-source multicast, Yin et~al.~\cite{Yin} showed that a coding gain requires a \(K_4\) minor. To treat multiple independent unicasts we represent distances by dimensions of subspaces.

\begin{proof}[Proof of Theorem~\ref{thm:width}]
Suppose the treewidth is at most two. For a code of \(T\) rounds, let \(b_e\le T c_e\) be the total number of field elements transmitted on \(e\) in both directions. Lemma~\ref{lem:route} in Appendix~\ref{sec:subspaces} routes \(B\) units per demand with loads at most \(b_e\), on the original graph. Dividing all path weights by \(T\) gives the coded rate \(B/T\) within the given capacities.

Conversely, \(G_3\) has treewidth three by Proposition~\ref{prop:width}, and~\eqref{eq:finite} holds over the chosen field. The bipartite construction of Corollary~\ref{cor:unit} preserves treewidth. For every new middle vertex \(z\) on a path replacing \(uv\), attach a bag \(\{u,v,z\}\) to an old bag containing \(u,v\). For each terminal leaf attach a bag containing it and its neighbor. The width stays at most three. Deleting the leaves and contracting one edge of each two-edge path recovers \(G_3\) after merging parallel edges, so the width is exactly three. All relays preserve linearity.
\end{proof}

The minimum concerns the existence of a gain. For instance, \(G_2\) has treewidth three and its specified demands give equal rates.

\section{A second family with a two-vertex separator}\label{sec:variant}

The two kinds of lists need not be split between the two boundary roles. Giving both lists to both roles yields another construction. This time deleting \(O,Z\) leaves \(m\) separate components. We give its rates to show how the saving in~\eqref{eq:saving} persists with a different set of demands.

\begin{proposition}\label{prop:other}
For every \(m\ge2\) there is a simple bipartite planar graph \(F_m\) of treewidth three with \(9m+2\) vertices, \(17m+1\) edges, and \(8m^2\) independent unicasts, with
\[
 \flow=1-\frac{m-2}{4m(8m-1)},\qquad \code=1.
\]
In \(F_3\), a code of rate \(826/829\) for all 72 messages beats the routing optimum \(275/276\).
\end{proposition}
\begin{proof}
\idea{Graph and demands}
Use the roles of Section~\ref{sec:graph} but keep all \(L_i,R_i\) distinct, with only \(O,Z\) shared between fans. In the disk drawing put each \(L_i\) on \(ZU_i\) and each \(R_i\) on \(ZY_i\), in place of the joined boundary vertices. The triangles between neighboring fans have empty interiors. This proves planarity. The treewidth is again three. Use a path of bags \(\{O,Z,w_j,w_{j+1}\}\) in the order of Proposition~\ref{prop:width}. For every far vertex other than \(O\), attach a bag consisting of that vertex and its neighbors to a path bag containing the neighbors. The same four branch sets give a \(K_4\) minor.

Keep \(h=m-1\) and put \(g=2h\). Table~\ref{tab:second} gives all capacities.

\begin{table}[tb]
\centering
\caption{Links of \(F_m\), with the same neighbor order convention as in Table~\ref{tab:edges}.}\label{tab:second}
\plate{4.2pt}
\begin{tabular}{@{}llll@{}}
\toprule
Role & Neighbors & Capacities & \(m=3\)\\
\midrule
\(A_i\)& \(Z,U_i,V_i\) & \(g,1,1\)& \(4,1,1\)\\
\(B_i\)& \(Z,V_i,Y_i\) & \(g,1,1\)& \(4,1,1\)\\
\(C_i\)& \(U_i,V_i\) & \(1,2g+1\)& \(1,9\)\\
\(D_i\)& \(V_i,Y_i\) & \(2g+1,1\)& \(9,1\)\\
\(L_i\)& \(Z,U_i\)& \(g,3\)& \(4,3\)\\
\(R_i\)& \(Z,Y_i\)& \(g,3\)& \(4,3\)\\
\midrule
\(O\)& \(U_i,V_i,Y_i\)& \(6,4g+3,6\)& \(6,19,6\)\\
\(O\)& \(Z\) (once)& \((4m-1)g\)& \(44\)\\
\bottomrule
\end{tabular}
\end{table}

In each fan every \(S\in\{A,B,L,R\}\) sends both lists \(p_{S,j},q_{S,j}\) to \(C_j,D_j\), respectively, for \(j\ne i\). It also sends a symbol \(x_S\) to \(Y_i\) if \(S=A,L\) and to \(U_i\) if \(S=B,R\). Vertex \(C_i\) has two independent symbols \(u_C,v_C\) for \(R_i\), and \(D_i\) has \(v_D,y_D\) for \(L_i\). The last two pairs thus carry two sessions each.

There are \(4(g+1)+4=8m\) messages per fan. The four \(x\)-messages have distance three. The remaining pairs have disjoint neighborhoods and distance four, as in Lemma~\ref{lem:distance}. Summing the distances and capacities gives
\[
 \HH=32m^2-4m,\qquad \CC=32m^2-5m+2 .
\]

\idea{Coding}
Complete each list by~\eqref{eq:parity}. For every \(S\in\{A,B,L,R\}\) define
\[
 v_S=\begin{cases}
 x_S-q_S,&S=A,L,\\
 x_S-p_S,&S=B,R,
 \end{cases}
 \qquad
 \begin{aligned}
 u_S&=v_S+p_S,\\
 y_S&=v_S+q_S .
 \end{aligned}
\]
Use \(p_C=u_C-v_C\) and \(q_D=y_D-v_D\). The scalar records~\eqref{eq:records} are unchanged. At \(Z\) there are now \(4m\) paired lists, each sent in \(g\) symbols. The same difference reports prove Lemma~\ref{lem:differences}. In addition, for any two of \(A,B,L,R\) the hub can compare their \(u\)-values by adding their \(v\)- and \(p\)-differences. It can likewise compare their \(y\)-values.

Deliver the \(x\)-symbols by comparing \(y_A,y_L\) with \(y_B\) at \(Y_i\), and \(u_B,u_R\) with \(u_A\) at \(U_i\). Deliver each indexed symbol through \(V_i\) using~\eqref{eq:pcompare} or~\eqref{eq:qcompare}. Send \(u_C-u_R,v_C-v_R\) via \(Y_i\) to \(R_i\), and \(v_D-v_L,y_D-y_L\) via \(U_i\) to \(L_i\). For example,
\[
 u_C-u_R=(u_C-u_A)+(v_A-v_R)+(p_A-p_R).
\]
The first term is a report at \(U_i\) and the other two are available by the comparisons above. The identity for \(y_D-y_L\) follows by reflection. Each destination knows the subtracted term.

The edge \(OZ\) carries \((4m-1)g\) reports. At \(U_i,Y_i\) the spoke carries two reports and four answers. At \(V_i\) it carries three reports and \(4g\) answers. Each \(Z\)-incidence carries \(g\) symbols. Each other incidence carries one record, with two answers returning on \(U_iL_i,Y_iR_i\) and \(2g\) returning on each of \(V_iC_i,V_iD_i\). Thus Table~\ref{tab:second} supports the same four-stage pipeline. The first stage sends \(4mg+10m=k+2m\) entries and the second retains \(3m+g\) scalar references. Again~\eqref{eq:rule} gives \(m-2\). The cut at \(C_i\) has \(2g+2\) units for as many demands, giving \(\code=1\). For \(m=3\) the stage counts are \(78,65,72,60\), and \mbox{\(826\cdot276-829\cdot275=1\)}.

\idea{Routing}
Put \(\dd=(m-2)/\HH\) and \(r=1-\dd\). Use the same paths and reflections as in Table~\ref{tab:paths}, with weights
\begin{align*}
 x&=1/4-(6m-1)\dd, & y&=1/4+3(g+1)\dd/2,\\
 c&=(g+1)\dd, & z&=4m\dd,\qquad \ell=(g+3)\dd/2 .
\end{align*}
These are nonnegative since \(0\le\dd<1/(30m)\). Direct substitution yields
\begin{align*}
 x+y+z&=(1+(g+1)\dd)/2, & x+y+c+\ell&=1/2-\dd,\\
 x+z+c&=1/4, & y+z+\ell&=g/(4m).
\end{align*}
The far targets~\eqref{eq:far} at \(A,C,L\) are \(x+y+z,c,\ell\), respectively. The near targets~\eqref{eq:near} at \(U,V,Z\) are \(1/2-\dd,1/2,g/2\), respectively, with the last taken over all fans. The four identities give these counts exactly. The available demand volumes suffice since \(x+y+c\le1/2\) and \(z+\ell<1/2\). In~\eqref{eq:incidences} the load on \(AZ\) is
\[
  2y+2z+\ell=g/(2m)-\ell<1 .
\]
Every other incidence on this side carries at most \(1/2\). For \(m=3\) the weights in order are \(104,153,10,24,7\) in units of \(1/552\), and \(AZ\) carries \(361\) such units. Lemma~\ref{lem:completion} applies because the same distance and neighborhood conditions hold. This attains \(\CC/\HH\).
\end{proof}

\section{How many reports does the hub need?}\label{sec:reports}

The comparison in \(G_3\) uses 53 reports. If a single encoder had all the stage-1 records, 51 would suffice. We can make this difference precise using index coding with coded side information~\cite{LDH}. The following auxiliary problem isolates the role of the separate locations of the records.

Keep stage 1 of \(G_m\) fixed. Give each demand its own decoder with access to a common transcript and just the local summand used for that demand in Section~\ref{sec:code}. Table~\ref{tab:side} lists the summands. Each decoder must recover its requested symbol with zero error. The cost is the transcript length in symbols of \(\grp\). A central encoder sees all stage-1 records. In the distributed version each near vertex sees only its own incoming records and the earlier transcript. The transcript so far determines the next speaker or whether to stop. Each transmitted symbol can be an arbitrary function of the speaker's records and that history.

\begin{table}[tb]
\centering
\caption{Local information for the reporting problem. Symbols in each row correspond in order.}\label{tab:side}
\plate{5pt}
\begin{tabular}{@{}ll@{}}
\toprule
Desired symbol & Local summand\\
\midrule
\(p_{S,i},q_{S,i}\) from other fans & \(p_C,q_D\)\\
\(x_A,x_B\) & \(y_B,u_A\)\\
\(v_L,v_R\) & \(v_A,v_A\)\\
\(v_C,v_D\) & \(v_R,v_L\)\\
\(p_C,q_D\) & \(p_{A',i},q_{B',i}\)\\
\bottomrule
\end{tabular}
\end{table}

\begin{proposition}\label{prop:report}
For \(N\) batches of \(G_m\), the minimum worst-case transcript lengths in the central and distributed versions are, respectively,
\[
 N(k-3m)\qquad\text{and}\qquad N(k-3m+2).
\]
Both optima allow nonlinear operations and joint coding across the \(N\) batches.
\end{proposition}
\begin{proof}
Treat each symbol in the following argument as a vector of \(N\) symbols. If the transcript and \(d\) extra vectors determine all the inputs, then its worst-case length is at least \(N(k-d)\). Indeed, pad shorter transcripts to the maximum length, using the public stopping rule, and count the \(q^{Nk}\) input tuples.

\idea{Central encoder}
Supply the three extra vectors \(v_A,p_C,q_D\) in every fan. By Table~\ref{tab:side}, \(v_A\) gives \(v_L,v_R\) using the transcript, and these give \(v_D,v_C\). The other two extra vectors give every indexed message. Compute \(x_A=v_A+q_A\) and \(u_A=v_A+p_A\), then decode \(x_B\) using \(u_A\). This determines all inputs and proves the lower bound with \(d=3m\).

For achievability, send the \(6mh\) indexed corrections and, within each fan, the five differences \(v_S-v_A\) for \(S=B,C,D,L,R\). The central encoder can compute these by Lemma~\ref{lem:differences}. The indexed corrections give the two reverse corrections by negation. They also give \(p_B-p_A\) by subtracting the corrections for \(A,B\) at each index \(j\ne i\) and using~\eqref{eq:parity}. Likewise they give \(q_A-q_B\). The remaining corrections follow from the five \(v\)-differences. The count is \(6mh+5m=k-3m\).

\idea{Distributed encoders}
Fix a fan \(i\). We claim that the transcript together with \(u_A,u_L\) determines \(u_C\) in this fan. Suppose two inputs give the same transcript and agree on \(u_A,u_L\) but disagree on \(u_C\). In the first input change only \(p_C\), by exactly the change in \(u_C\). The observations at \(U_i\) are now those of the second input. All other reporting vertices still see their first observations, since \(v_C\) has stayed fixed. By induction every speaker produces the same transcript. Yet \(A'\) must decode a changed \(p_C\) with unchanged \(p_{A',i}\), which is impossible. Similarly the transcript and \(y_B,y_R\) determine \(y_D\).

Now withhold \(p_C,q_D\) in fan \(i\) from the extra vectors of the central argument. We still recover every \(v\)-value other than \(v_B\) and all indexed messages addressed to other fans. In particular we have all the lists sent \emph{from} fan \(i\), including their parity coordinates. Hence we know \(u_A,u_L,y_R\) there. Using \(u_A\) we decode \(x_B\) and obtain \(v_B=x_B-p_B\) and \(y_B=v_B+q_B\). The claim recovers \(u_C,y_D\), so subtraction recovers the two withheld vectors. The central argument now finishes with \(d=3m-2\). The reports of stage 2 attain this bound, since
\[
 2(3m-1)h+7m=k-3m+2 .
\]
\end{proof}

The common transcript measures the information needed at \(O\). In the actual network the hub sends separate corrections and pays for every hop. The lower bound in Proposition~\ref{prop:report} applies only with the specified stage-1 records and decoder information.

\begin{figure*}[t]
\centering
\includegraphics[width=.91\linewidth]{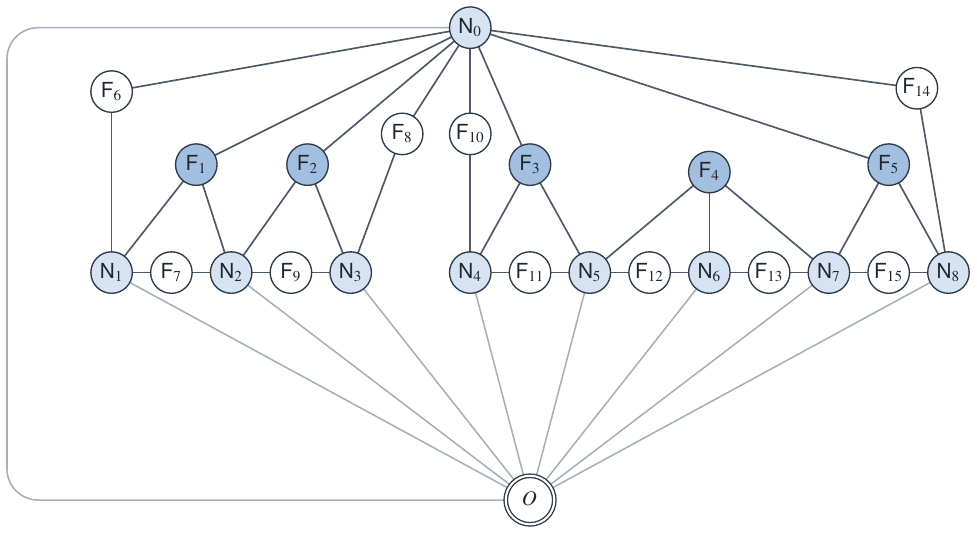}
\caption{The 44 physical links of \(J\). The double circle marks the hub \(O\). The near vertices \(\mathsf N_0,\ldots,\mathsf N_8\) are lightly shaded. The five darker vertices \(\mathsf F_1,\ldots,\mathsf F_5\) each impose one local equation in~\eqref{eq:five}. The other ten far vertices have no local check. The outer edge joins \(O\) to \(\mathsf N_0\).}\label{fig:compact}
\end{figure*}

\section{A planar example on 25 vertices}\label{sec:compact}

With 17 references,~\eqref{eq:rule} allows up to eight extra scalar entries for a strict saving. The construction below realizes these counts with five local equations, three of which have two coordinates. The main task is to ensure that every ambiguity left by the reports cancels in the corrections.

\begin{proposition}\label{prop:compact}
There is a simple bipartite planar graph \(J\) of treewidth three with 25 vertices, 44 edges and 68 independent unicasts on 44 distinct ordered pairs. Its optimal common routing rate is \(251/252\) and its common coding capacity is one. A zero-error binary linear code achieves
\begin{equation}\label{eq:smallgap}
 \frac{754}{757}>\frac{251}{252},\qquad
 754\cdot252-757\cdot251=1 .
\end{equation}
\end{proposition}

\begin{proof}
\idea{Graph and distances}
Join \(O\) to nine near vertices \(\nf0,\ldots,\nf8\). Table~\ref{tab:local} lists the neighbors of each far vertex \(\ffar1,\ldots,\ffar{15}\). These are the only links. To obtain a plane drawing, put the near vertices on a convex polygon in cyclic order \(0,\ldots,8\). The first five neighbor triples span triangles with disjoint interiors. Put the corresponding far vertices inside them and join each to the three corners. Put each remaining far vertex on the segment between its two neighbors, retaining only the two resulting edges. Draw the spokes from \(O\) in the other disk on the sphere. Figure~\ref{fig:compact} shows the graph.

Here too the treewidth is three. Triangulate the polygon by a fan at \(\nf0\), then replace the diagonal \(\nf0\nf6\) by \(\nf5\nf7\). Use the triangles as bags, joining triangles across their shared diagonals. This gives a tree, and the triangles at any corner form a path. Add \(O\) to every bag. Each neighbor set in Table~\ref{tab:local} lies in a triangle, so we can attach each far vertex with its neighbors in one new bag. This gives width at most three. The cycle \(\nf0\ffar6\nf1\ffar7\nf2\ffar2\nf0\) with the spokes to its three near vertices is a subdivision of \(K_4\).

\begin{table}[tb]
\centering
\caption{Messages from \(\ffar{i}\) in \(J\). Neighbors are indexed by \(j\) for \(\nf{j}\). Each of \(B,C,Q,S\) represents two symbols. All other entries, including \(C_1,C_2\), are scalars.}\label{tab:local}
\plate{3.5pt}
\begin{tabular}{@{}rc*{4}{l}@{}}
\toprule
\(i\)& Neighbors & \multicolumn{4}{l}{Messages and destinations}\\
\midrule
 1 & 012 & \(w\to\nf{3}\) & \(B\to\ffar{11}\) & \(C\to\ffar{15}\) & \\
 2 & 023 & \(u\to\nf{1}\) & \(B\to\ffar{11}\) & \(C\to\ffar{15}\) & \\
 3 & 045 & \(a\to\ffar{7}\) & \(b\to\ffar{9}\) & \(Q\to\ffar{13}\) & \(C\to\ffar{15}\)\\
 4 & 567 & \(Q\to\ffar{10}\) & \(S\to\ffar{14}\) & & \\
 5 & 078 & \(a\to\ffar{7}\) & \(b\to\ffar{9}\) & \(B\to\ffar{11}\) & \(S\to\ffar{12}\)\\
\midrule
 6 & 01 & \(v\to\nf{2}\) & \(w\to\nf{3}\) & \(B\to\ffar{11}\) & \(C_1\to\ffar{15}\)\\
 7 & 12 & \(a\to\nf{0}\) & \(u\to\ffar{8}\) & & \\
 8 & 03 & \(u\to\nf{1}\) & \(v\to\nf{2}\) & \(B\to\ffar{11}\) & \(C_2\to\ffar{15}\)\\
 9 & 23 & \(b\to\nf{0}\) & \(v\to\ffar{6}\) & & \\
10 & 04 & \(Q\to\nf{5}\) & \(a\to\ffar{7}\) & \(b\to\ffar{9}\) & \(C\to\ffar{15}\)\\
11 & 45 & \(B\to\nf{0}\) & \(Q\to\ffar{13}\) & & \\
12 & 56 & \(S\to\nf{7}\) & \(Q\to\ffar{10}\) & & \\
13 & 67 & \(Q\to\nf{5}\) & \(S\to\ffar{14}\) & & \\
14 & 08 & \(S\to\nf{7}\) & \(a\to\ffar{7}\) & \(b\to\ffar{9}\) & \(B\to\ffar{11}\)\\
15 & 78 & \(C\to\nf{0}\) & \(S\to\ffar{12}\) & & \\
\bottomrule
\end{tabular}
\end{table}

Twenty ordered pairs occur once and 24 occur twice. For the 20 demands to near vertices the endpoints are nonadjacent. For the other 48 their neighborhoods are disjoint. Bipartiteness and paths through \(O\) give distances three and four, respectively. Hence \(\HH=20\cdot3+48\cdot4=252\).

\idea{Five checks}
Use the group \(\grp\) of Section~\ref{sec:code}. List the blocks in near-vertex order, starting at \(\nf0\), as
\[
  (A,B),\ u,\ v,\ w,\ P,\ Q,\ R,\ S,\ T .
\]
Here \(u,v,w\) are scalars, and the capital letters are pairs. Write \(A=(a,b)\) and \(C=A+B\). Call a list consistent if
\begin{equation}\label{eq:five}
\begin{gathered}
 u+v=a,\qquad v+w=b,\qquad P+Q=B,\\
 Q+S=R,\qquad S+T=C .
\end{gathered}
\end{equation}
The nine scalar entries of \(A,B,v,Q,S\) are free.

Each \(\ffar{i}\) has a \emph{private} copy of its neighbors' blocks. For \(i\le5\) it enforces just the \(i\)th equation in~\eqref{eq:five}, in reading order. Every such local record extends to a consistent list by choosing the free entries above. For each of the last ten rows, first complete its two blocks to a triangle by solving the corresponding check for a missing entry or pair. Any unconstrained entries can be set to zero. Different rows need not agree on any block.

An arrow in Table~\ref{tab:local} uses a quantity that can be evaluated from the indicated blocks at either end, by substitution in~\eqref{eq:five}. For instance, \(\ffar7\) reads \(u\) directly, and \(\ffar8\) evaluates \(u=a-b+w\). The two values agree on a consistent list. The sender's value is the message. The receiver's value will serve as side information.

The entries of each row are independent coordinates for its private record. In rows 1 and 2 recover \(A=C-B\), then use \(w\) or \(u\) to recover \(v\). In rows 3, 5, 10 and 14 recover \(A,B\) and use \(Q\) or \(S\) to fill the remaining blocks. In row 6 put \(b=v+w,\ a=C_1-B_1,\ u=a-v\). In row 8 put \(a=u+v,\ b=C_2-B_2,\ w=b-v\). In the remaining rows a single addition or subtraction supplies the missing block. Thus all 68 input symbols can be chosen independently, even where letters recur across rows.

\idea{Computing the corrections}
Each \(\ffar{i}\) sends its copy of every adjacent block to the corresponding near vertex. These are \(68+8=76\) scalar transmissions. Each near vertex keeps the copy from its first neighbor in index order other than \(O\) and sends every other copy minus this reference to \(O\). This takes \(76-17=59\) transmissions.

The hub can reconstruct one collection of private records with the reported differences. Write each copy as its unknown reference plus a known offset. Substitution in the five local checks gives~\eqref{eq:five} for the references with known additive offsets. Set \(A,B,v,Q,S\) to zero and solve successively for \(u,w,P,R,T\). The reconstructed records and the actual records differ by a common shift at each near vertex. These shifts form a consistent list since the offsets cancel. For every arrow the two endpoint evaluations therefore shift by the same amount. This proves the kernel inclusion of Section~\ref{sec:criterion}. The hub can subtract the reconstructed evaluations to get the required correction.

For example, use subscripts to identify private copies at the far vertices. For the message from \(\ffar7\) to \(\ffar8\) the hub needs
\[
\begin{aligned}
 &u_7-(a_8-b_8+w_8)\\
 &\quad=(u_7-u_1)+(a_1-a_8)+(v_2-v_1)\\
 &\qquad\quad +(b_8-b_2)+(w_2-w_8).
\end{aligned}
\]
The checks at \(\ffar1,\ffar2\) give the identity. Each difference on the right compares two copies at the same near vertex, so the reports give all five differences.

The hub sends the sender's value minus the receiver's value for each of the 68 symbols. A near destination uses its reference. A far destination receives its correction through its lowest-indexed neighbor, costing 48 further transmissions, and uses its private record. Each destination adds its own value to recover the message.

\idea{Shared capacities}
Give each edge as many slots as it uses in the four stages, counting both directions. For example, the capacity of \(\ffar{i}\nf{j}\) is the width of block \(j\) plus the number of messages addressed to \(\ffar{i}\) if \(j\) is its least neighbor index, and just the width otherwise. For the spokes \(O\nf0,\ldots,O\nf8\) the capacities are
\[
 (44,8,9,4,16,14,8,20,4).
\]
Thus \(\CC=76+59+68+48=251\). We have \(\HH-\CC=17-2\cdot8=1\), so Proposition~\ref{prop:batch} with \(s=4\) and \(n=754\) gives~\eqref{eq:smallgap}. The cut at \(\ffar7\) has capacity \(5+1=6\) with two outgoing and four incoming messages. Hence \(\code=1\) by Section~\ref{sec:cut}.

\begin{table}[tb]
\centering
\caption{Paths avoiding \(O\) in \(J\), in units of \(1/504\). The tuple \((i,x,j,y)\) denotes \(\ffar{i}\nf{x}\ffar{j}\nf{y}\). A fifth index \(l\) appends \(\ffar{l}\).}\label{tab:bypass}
\plate{2.9pt}
\begin{tabular}{@{}lr@{\quad}lr@{\quad}lr@{}}
\toprule
Path & Units & Path & Units & Path & Units\\
\midrule
\((1,2,9,3)\)&6 & \((5,7,4,5,12)\)&20 & \((7,1,1,0,8)\)&4\\
\((1,2,2,3)\)&200 & \((6,0,1,2)\)&19 & \((10,4,11,5)\)&16\\
\((2,0,10,4,11)\)&10 & \((6,0,2,2)\)&19 & \((10,4,3,5)\)&364\\
\((2,0,3,4,11)\)&114 & \((6,1,7,2)\)&6 & \((13,6,4,5)\)&60\\
\((2,0,3,5,11)\)&32 & \((6,0,8,3)\)&6 & \((14,8,15,7)\)&14\\
\((2,0,5,7,15)\)&30 & \((6,0,2,3)\)&38 & \((15,8,14,0)\)&10\\
\((3,5,12,6,13)\)&8 & \((7,1,6,0)\)&6 & \((15,8,5,0)\)&480\\
\((5,7,13,6,12)\)&8 & \((7,1,1,0)\)&234 & \((15,7,4,6,12)\)&428\\
\bottomrule
\end{tabular}
\end{table}

\idea{A matching flow}
Use units of \(1/504\), with 502 units per session. Table~\ref{tab:bypass} sends at most 490 units per ordered pair, so either session may carry the listed traffic on a repeated pair. All paths are shortest. Only \(\nf0\ffar5\) carries more than 504 units. Its load is 510 and its capacity is \(4\cdot504\) units. In index order the internal far visits and all near visits, in these units, are
\[
\begin{aligned}
 504a&=(257,257,510,508,510,6,6,6,6,\\
     &\hphantom{=(}10,16,8,8,10,14),\\
 504b&=(1002,250,250,250,504,500,504,500,504).
\end{aligned}
\]
These are exactly the counts in~\eqref{eq:far} and~\eqref{eq:near} for \(r=502/504\). As the two ends of each demand use disjoint near vertices, Lemma~\ref{lem:completion} completes the flow through \(O\).
\end{proof}

\section{Conclusion}\label{sec:conclusion}

Planarity permits a linear coding gain at treewidth three. At treewidth two the dimension argument of Appendix~\ref{sec:subspaces} routes every linear code within its own edge budgets. Can nonlinear coding do better there?

How large can the gain be? Let \(\Gamma_{\rm pl}\) be the supremum of \(\code/\flow\) over planar instances with \(\flow>0\). Let \(\phi\) be the minimum cut capacity per separated demand over cuts separating at least one demand. Section~\ref{sec:cut} gives \(\code\le\phi\). For cuts and fractional routing we can combine both orientations of each pair, retaining multiplicity. The flow--cut characterization in Theorem~3.2 of Gupta et~al.~\cite{GNRS} and the planar \(L_1\) embedding in Theorem~1.1 of OpenAI~\cite{PlanarL1}, a preprint released with a Lean formalization, give \(\phi/\flow\le C_{\rm pl}\) for a universal constant. Applying these results componentwise and taking \(G_4\) for the lower bound gives
\[
 \frac{200}{199}\le\Gamma_{\rm pl}\le C_{\rm pl}<\infty .
\]
Thus a coding gain cannot grow without bound while the supply graph stays planar. Without~\cite{PlanarL1}, Rao's embedding~\cite{Rao} still bounds the gain by \(O(\sqrt{\log n})\) on \(n\) vertices. The optimal constant and the fewest terminal locations needed for a strict gain remain to be determined.

\appendices
\section{Routing linear codes at treewidth two}\label{sec:subspaces}

We prove the lower bound on treewidth in Theorem~\ref{thm:width}. The idea is to represent shortest-path distances by dimensions. One transmission can then increase a suitable dimension by at most the length of the edge it uses.

For subspaces \(U,V\) of dimension \(N\) put
\[
 \delta(U,V)=N-\dim(U\cap V)=\dim(U+V)-N.
\]
The triangle inequality for this metric follows by intersecting \(U\cap W\) and \(V\cap W\) inside an \(N\)-dimensional space \(W\).

\begin{lemma}\label{lem:subspaces}
Let \(G\) be a connected graph of treewidth at most two with positive even integer edge lengths and shortest-path distance \(d\). Over any infinite field \(K\) there exist an integer \(N\) and \(N\)-dimensional subspaces \(U_v\) of \(K^{2N}\) such that
\[
 \delta(U_u,U_v)=d(u,v)\qquad(u,v\in V).
\]
\end{lemma}
\begin{proof}
Fix a tree decomposition with bags of size at most three. We first realize all distances within bags and all distances from one chosen vertex by sets. We then use changes of basis to realize all pairs at once.

\idea{Distances from one vertex}
Fix \(r\) and root the decomposition at a bag containing \(r\). Visit parents before children. Give \(r\) the empty set. We assign a finite set \(S_v\) to each vertex at its first appearance, so that
\begin{equation}\label{eq:sets}
 |S_v|=d(r,v),\qquad |S_u\mathbin{\triangle}S_v|=d(u,v)
\end{equation}
where the second equality is required only within a bag. Here \(\triangle\) denotes symmetric difference.

When assigning \(z\), at most two vertices in its bag have sets already. One of them, say \(x\), lies on a shortest path from \(r\) to \(z\). In the root bag take \(x=r\). In any other bag the intersection with its parent separates new vertices from \(r\), since the bags of a vertex form a subtree and every edge lies in a bag. Call the other assigned vertex \(y\), using \(y=x\) if necessary.

Put \(a=d(x,z)\), \(b=d(y,z)\), \(c=d(x,y)\) and \(p=(a+c-b)/2\). The lengths and triangle inequalities give an integer \(0\le p\le a\). Since \(d(r,x)+a=d(r,z)\le d(r,y)+b\),
\[
 |S_y\setminus S_x|=\tfrac12\big(c+d(r,y)-d(r,x)\big)\ge p .
\]
Take \(S_z\) to be \(S_x\) together with \(p\) elements of \(S_y\setminus S_x\) and \(a-p\) fresh elements. Its distance to \(S_y\) is \(c+a-2p=b\). This proves~\eqref{eq:sets} by induction.

\idea{Compatible changes of basis}
Choose \(N\) large enough to use the same ground set \(\{1,\ldots,N\}\) for every choice of \(r\). In a basis \(e_1,f_1,\ldots,e_N,f_N\), represent a set \(S\) by the span of \(e_i\) for \(i\in S\) and \(f_i\) otherwise. The distance \(\delta\) between two such spans equals the size of the symmetric difference.

Within a bag, all these representations are equivalent by permuting coordinate pairs and swapping the two vectors in some pairs. Indeed, first make one set empty by swaps. The sizes of the other two sets and of their intersection are determined by the three distances. A permutation now identifies the sets, with the same argument for smaller bags.

Fix one representation \(L_v\) obtained from a single root, and fix a root bag for the rest of the proof. For each parent--child link \(A,B\) choose an invertible linear map \(M_{AB}\) with \(M_{AB}L_v=L_v\) for \(v\in A\cap B\). Set \(P_{\rm root}=I\) and \(P_B=P_A M_{AB}\). Assign
\[
 U_v=P_A L_v\qquad(v\in A).
\]
This is well defined by connectedness of the bags containing \(v\). All distances within a bag remain exact. Along a shortest path the triangle inequality gives \(\delta(U_u,U_v)\le d(u,v)\).

For any one pair \(u,v\), equality is possible. Take the set representation rooted at \(u\) and write its subspaces as \(L'_w\). In every bag \(A\) choose an invertible \(Q_A\) taking \(L_w\) to \(L'_w\) for \(w\in A\), as just proved. For a shared vertex \(w\), both \(Q_A\) and \(Q_B\) send \(L_w\) to \(L'_w\). Thus \(M_{AB}=Q_A^{-1}Q_B\) is allowed. The product along the path to \(A\) telescopes to \(P_A=Q_{\rm root}^{-1}Q_A\). Hence \(U_w=Q_{\rm root}^{-1}L'_w\) for every \(w\), so the distance between \(u\) and \(v\) is exact by~\eqref{eq:sets}.

\idea{All pairs at once}
Drop invertibility temporarily. The conditions \(M_{AB}L_v\subseteq L_v\) on shared vertices are linear, so each \(P_A\) is polynomial in the free coordinates of the maps \(M_{AB}\). For each pair \(u,v\) concatenate the transformed basis columns for \(L_u,L_v\), choosing one bag per vertex. The preceding choice gives rank \(N+d(u,v)\), so a minor of that order is a nonzero polynomial. Multiply one such minor per pair and all determinants \(\det M_{AB}\). The product is nonzero as a polynomial since the identity is an allowed choice on every link. Over an infinite field it is nonzero at some point, giving invertible maps and all the required distances simultaneously.
\end{proof}

The restriction to three vertices in a bag matters. Four singleton sets on \(\{1,2,3,4\}\) have pairwise distances two, as do \(\varnothing,\{1,2\},\{1,3\},\{2,3\}\). In dimension eight the first four spans have trivial common intersection. The second four share \(f_4\). No change of basis identifies these two configurations.

\begin{lemma}\label{lem:route}
Suppose a fixed-schedule zero-error vector-linear code sends \(B\) symbols per demand on a graph of treewidth at most two. Let \(b_e\) count its transmitted field elements on edge \(e\), summed over time and both directions. There is a fractional routing of \(B\) units per demand with edge loads at most \(b_e\).
\end{lemma}
\begin{proof}
It suffices to prove the claim for a connected graph, since a positive-rate code cannot serve a pair in different components. By fractional routing duality it suffices to prove, for all nonnegative edge lengths \(\ell_e\),
\begin{equation}\label{eq:priced}
 B\sum_j d(s_j,t_j)\le\sum_e b_e\ell_e ,
\end{equation}
where \(d\) is shortest-path distance for \(\ell\). Indeed, the set of load vectors for routing \(B\) units per pair is a compact convex polytope. Adding the nonnegative orthant gives the closed convex set of feasible budgets. If \(b\) lies outside, a linear functional takes a strictly smaller value at \(b\) than anywhere in this set. Its coefficients must be nonnegative. Using them as lengths, the minimum cost in the set is the left side of~\eqref{eq:priced}, a contradiction. By continuity we need only positive rational lengths. Scaling makes them even integers.

For the dimension count, extend the coefficient field \(\mathbb F\) to \(K=\mathbb F(\theta)\) with \(\theta\) indeterminate, and apply Lemma~\ref{lem:subspaces}. Index the \(kB\) scalar inputs by \(i\), with source \(s(i)\), destination \(t(i)\) and coordinate row \(a_i\). Represent each transmitted symbol by its row \(h\) of coefficients on the inputs. Even for a nonlinear decoder, \(a_i\) lies in the span of the rows at \(t(i)\). Otherwise a vector in their common kernel with nonzero \(i\)th coordinate would be indistinguishable from zero. These span inclusions persist over \(K\).

Start with the subspace
\[
 \mathcal W_0=\sum_i a_i\otimes U_{s(i)}
 \ \subseteq\ K^{kB}\otimes_K K^{2N}.
\]
Here \(h\otimes U\) denotes the subspace of all \(h\otimes u\) with \(u\in U\). Process transmissions in time order, breaking ties arbitrarily. When \(x\) sends \(h\) to \(y\) on edge \(e\), adjoin \(h\otimes U_y\) to the current space. It already contains \(h\otimes U_x\), since the sender combines local input rows and earlier arrivals. Thus the dimension increases by at most
\[
 \delta(U_x,U_y)=d(x,y)\le\ell_e.
\]
At the end the space contains \(a_i\otimes(U_{s(i)}+U_{t(i)})\) for every \(i\). These subspaces are in direct sum because the \(a_i\) are distinct coordinate rows. Thus the total dimension increase is at least \(\sum_i d(s(i),t(i))=B\sum_j d(s_j,t_j)\) and at most \(\sum_e b_e\ell_e\). This proves~\eqref{eq:priced}.
\end{proof}

\section{Lean certificates}\label{sec:checking}

The certificates in \texttt{lean/planar} (Section~\ref{sec:intro}) use Lean~4.35.0. Three of them cover \(J,G_3,F_3\) with the standard library alone. Each fixes the same graph, capacities and demands for coding and routing. A fourth proves Theorem~\ref{thm:width}.

\idea{Binary codes and flows}
Induction on XOR gates verifies each output for all inputs and checks that the sender has its operands in time. Slot checks enforce shared edge capacities. Integer potentials give lower bounds on path lengths. The matching flows for \(J,G_3,F_3\) use 110, 108 and 126 positive paths, respectively, counted by session. Each demand receives 502, 454 or 550 units of \(1/(2\HH)\), respectively. Lean also checks the 60 distinct ordered pairs in \(G_3\) and the binary cut bounds at \(\ffar7\) in \(J\) and \(C_1\) in \(G_3,F_3\).

\idea{Scope}
Lean checks the finite tests by kernel reduction, with no native evaluation or extra axioms. The drawing checks use integer segment predicates or a rotation system. Their geometric interpretation, the passage to real flows and suprema for the finite examples, the infinite families and the reporting bounds are proved outside these certificates.

\idea{Signs}
Binary execution cannot detect reversed subtractions. A separate integer calculation uses basis vectors for the inputs and checks all 200 decoding identities. For \(J\) it reads Tables~\ref{tab:local} and~\ref{tab:bypass}. It compares paths and binary reductions with the Lean data. The integer identities hold over every abelian group.

As a check on Lemma~\ref{lem:kernel}, append seven coordinate rows to the hub reports in each fan example. Use the \(p\)- and \(q\)-symbols for index one from \(A_2\), those for index two from \(A_3\), and \(v_{C_1},v_{C_2},v_{C_3}\). The resulting square integer matrices both have determinant of absolute value one.

\bibliographystyle{IEEEtran}
\bibliography{references}
\end{document}